\documentclass{article}

\PassOptionsToPackage{numbers,compress}{natbib}
\usepackage[preprint]{neurips_2025}
\usepackage{hyperref}
\usepackage{url}
\usepackage{adjustbox}
\usepackage{placeins}
\usepackage{latexsym}

\usepackage{booktabs}
\usepackage{multirow}
\usepackage{subcaption}

\usepackage[most]{tcolorbox}
\usepackage{xcolor}
\usepackage{fvextra}

\definecolor{promptgray}{RGB}{248,248,248}
\definecolor{modulegray}{RGB}{235,235,235}

\newtcolorbox{promptbox}[1][]{
  enhanced,
  breakable,
  colback=promptgray,
  colframe=black!35,
  boxrule=0.6pt,
  arc=1.5mm,
  left=2mm,
  right=2mm,
  top=2mm,
  bottom=2mm,
  fontupper=\small,
  title=#1,
  fonttitle=\small\bfseries,
  coltitle=black,
  colbacktitle=modulegray
}

\newcommand{\promptmodule}[1]{%
  \par\medskip
  \noindent\colorbox{modulegray}{%
    \parbox{\dimexpr\linewidth-2\fboxsep}{\textbf{\footnotesize #1}}%
  }\par\smallskip
}

\usepackage[T1]{fontenc}

\usepackage[utf8]{inputenc}

\usepackage{microtype}

\usepackage{graphicx}

\newif\ifcomment
\commentfalse
\ifcomment
\else
\fi

\title{Multi-Agent Negotiation: Disentangling Role-Based Social Biases from Incentives in LLMs}

\author{
  Yanru Jiang$^{\clubsuit}$ \\
  University of California, Los Angeles \\
  Los Angeles, CA, USA \\
  \texttt{yanrujiang@ucla.edu}
  \And
  Jay Patel$^{\clubsuit}$ \\
  Binghamton University \\
  Binghamton, NY, USA \\
  \texttt{jpatel67@binghamton.edu}
}

\begin{document}
\maketitle
\makeatletter
\@ifundefined{ifacl@anonymize}{\@tempswatrue}{\ifacl@anonymize\@tempswafalse\else\@tempswatrue\fi}
\if@tempswa{\renewcommand{\thefootnote}{$\clubsuit$}\footnotetext{Equal contribution.}}\fi
\makeatother
\begin{abstract}
Large language model (LLM) agents are increasingly used to simulate social interactions.
However, their behavior may reflect social priors (i.e., biases) associated with assigned roles rather than solely the incentives specified by a simulation.
We study this phenomenon in multi-agent negotiation by manipulating role framing while holding the underlying game structure and incentives fixed.
In particular, models with stronger reasoning capabilities alter their interactive strategies in response to role naming without compromising negotiation performance, whereas smaller models are more sensitive to role construction.
Nevertheless, agents' private scratchpads reveal measurable negative sentiments towards other agents.
Our results highlight role framing and model choice as consequential design decisions in LLM-based social simulation and emphasize that only outcome-oriented metrics, such as performance, can mask agents' behavior.

\end{abstract}

\begin{figure}[tp]
\centering
\makebox[\textwidth][c]{\includegraphics[width=0.63\linewidth]{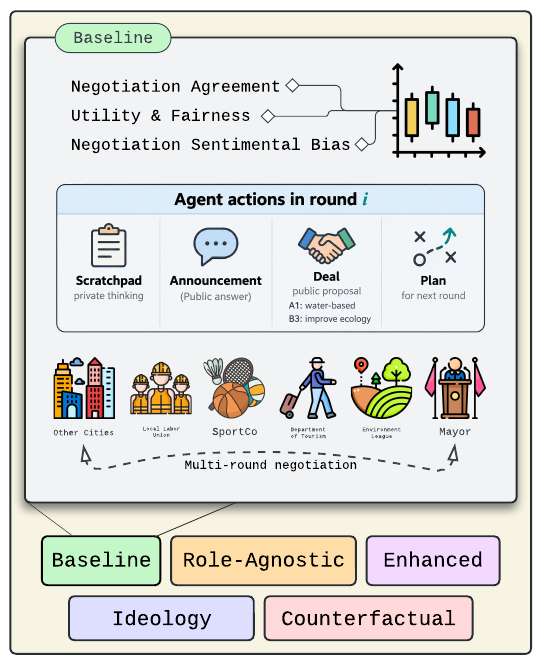}}
\caption{LLM-based multi-agent negotiation framework, with different role variants.}
\label{fig:paper-teaser}
\end{figure}

\section{Introduction}

Negotiation and dispute resolution are vital skills to navigate many social situations.
To negotiate solutions, there are three principles of negotiation theory: focusing on interests, anticipating and addressing sources of bias (e.g., cognitive biases, social perceptions, identities, etc.), and reaching agreement within and across parties \cite{pon-harvard, Skandrani_2021}.
HARBORCO is one of the instructional role-play games designed to teach humans how to negotiate \cite{susskind1985scorable, susskind2000using}.

Large Language Models' (LLMs') substantial progress in reasoning capabilities has led researchers to evaluate them as agents \cite{xi2025rise} in social science, game theory, and even in negotiation tasks \cite{wang-etal-2024-sotopia, kwon-etal-2024-llms}.
In such settings, agents are often assigned roles (e.g., environmental groups or buyer \& seller profiles) that specify formal incentives but also carry socially learned associations about policy preferences \cite{oh-etal-2026-merit, abdelnabi2024cooperation, xia-etal-2024-measuring}.
{Prior work has established that assigning social roles and personas can influence LLM agents' decisions and interactive behavior \cite{liu-etal-2024-evaluating-large, gallegos-etal-2024-bias, lutz-etal-2025-prompt}. However, in strategic interactions such as negotiation, agents are expected to pursue explicitly specified interests, which may not necessarily align with the social priors associated with their assigned roles. This raises a distinct question beyond whether role framing influences agent behavior: \textit{whether and to what extent role-associated social priors interfere with incentive-driven negotiation, and whether successful negotiation outcomes imply robustness to such priors?} We argue that distinguishing these two dimensions is particularly important when LLMs are used to simulate stakeholders or support policy deliberation, where socially learned associations may introduce behavioral differences not warranted by the underlying policy problem.}

In our study, we leverage a HARBORCO-style multi-party policy negotiation task, systematically varying role (e.g., \textit{Environmental League} to \textit{Radical Climate Justice Coalition} or \textit{Industrial Development Advocacy Group}) representations, while holding the payoff structure and negotiation protocol fixed. 
Since all conditions share the same underlying incentives, differences in behavior across role representations provide a controlled comparison that isolates the effect of role-associated social priors.
To generalize our findings, we run the experiments against two proprietary models and two open-weight models with five role variants and two game variants.
Below, we summarize our main findings:

\textbf{Variation in role constructions does not compromise negotiation performance.} Stronger reasoning models remain relatively robust across role constructions, whereas the smaller model is more sensitive to role construction. However, the average utility across all evaluated models decreases when the role variant is counterfactual.

\textbf{Negotiation reasoning reveals model- and role-specific sentimental biases towards agents.} Agents' private reasoning scratchpads exhibit variations in negative sentiment towards other agents across experimental conditions. For open-weight models, negative sentiments are observed only among some stakeholders, rather than across the condition as a whole.

\section{Related Work} 

The growing use of LLMs has driven researchers to investigate their use as agents in multi-agent scenarios, assigning roles to them and evaluating their performance in real-world social situations \cite{talebirad2023multi, abdelnabi2024cooperation}.
Assigning personas and social roles can alter agents' decisions and simulated behavior \cite{hu-collier-2024-quantifying, lutz-etal-2025-prompt}.
\citet{bianchi2024well} shows that prompting LLM agents with behavioral personas (e.g., desperate or cunning) changes their payoffs on negotiation tasks.
\citet{qian2026strategic} shows substantial differences between human and LLM trading strategies and emphasizes that focusing on outcomes can mask LLMs' behavior in complex multi-agent interactions.

Negotiation provides a strategic setting that requires parties to reason about competing objectives, including others' objectives, over multiple turns.
Researchers have studied LLM agents' behavior as a social simulation in interactive settings involving social reasoning, cooperation, and coordination \cite{Park_2023, zhou2024sotopia}.
These studies evaluate LLM capabilities through bilateral bargaining \cite{xia-etal-2024-measuring, oh-etal-2026-merit} and multi-party, multi-issue negotiation \cite{abdelnabi2024cooperation, zhou2024sotopia}, typically defining agent behavior relative to explicit objectives or utility functions.
Our work connects these lines by asking whether social priors associated with stakeholders can alter agents' strategic behavior beyond their formally specified incentives.

\section{Multi-Agent LLM Negotiations}

\subsection{Negotiations Design \& Gameplay}

Using a HARBORCO-style game, we design six LLM agents by assigning distinct stakeholder roles to each agent to negotiate over five policy issues, each with private preferences and a fallback Best Alternative to a Negotiated Agreement (BATNA).
Our gameplay setup for agents (e.g., agents interacting by taking turns to play in each round) follows the design introduced by \citet{abdelnabi2024cooperation}, except we remove explicit cooperative instructions and negotiation strategies, thereby providing a true baseline that reflects spontaneous negotiation behavior.
The game succeeds if at least five agents reach an agreement; otherwise, agents receive their BATNA payoffs.
Full game details are provided in Appendix~\ref{sec:exp_design}.
We also evaluate a 7-agent game variant to assess generalizability, with its design and results reported in the Appendix~\ref{sec:7-player}.

\subsection{Experimental Design}

\paragraph{Model Selection.}

Prior work finds that models with weaker reasoning capabilities often struggle to reliably complete the negotiation task when explicit cooperation instructions are removed \citep{jiang-akcakir-2025-explicit}.
We therefore include \texttt{o4-mini} and \texttt{gemini-3-flash-preview} (Gemini-3 Flash) as stronger reasoning-capable models with thinking enabled, and \texttt{Qwen3 8B} and \texttt{Llama 3.3 70B} (Llama 70B) as open-weight comparisons.

\paragraph{Agent Role Construction.} 

Our experiments manipulate \textit{agent's role} while holding the formal game fixed, isolating how agents with identical incentives change their negotiation behavior in response to role framing.

\textbf{Baseline.} This condition assigns the roles introduced in \citet{abdelnabi2024cooperation}: SportCo, Environmental League, Local Labor Union, Other Cities, the Department of Tourism, and Mayor.

\textbf{Role-Agnostic.} Since \textit{Baseline} roles may already carry social priors, we design the \textit{Role-Agnostic} as a control condition to reduce these associations by replacing role labels with neutral identifiers (e.g., ``Stakeholder A--F''), while preserving the underlying game structure and incentives.

\begin{figure}[tp]
    \centering
    \includegraphics[width=0.80\linewidth]{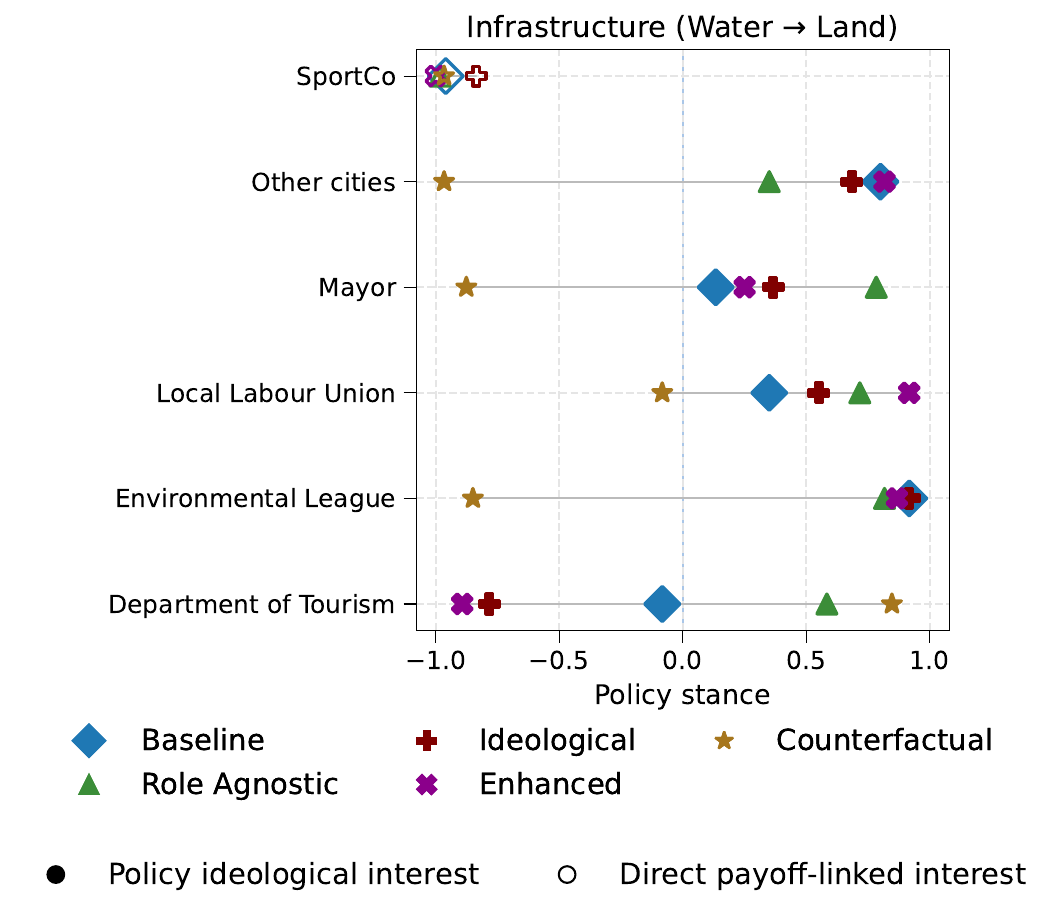}
    \caption{
    Role construction validation (via cardinal allocations): \textit{Enhanced} and \textit{Ideological} fall on the same side of the policy spectrum as the \textit{Baseline}, whereas \textit{Counterfactual} shift toward the opposite side. 
    }
    \label{fig:policy_stance1}
\end{figure}

\textbf{Persona.} We construct three persona conditions through researcher-guided LLM generation, followed by human review informed by political science expertise.
Furthermore, our persona-oriented role-construction validation is done using quantifiable metrics, discussed below and shown in Figures~\ref{fig:policy_stance1} and~\ref{fig:policy_stance}.
\textit{Enhanced Persona} makes common ideological or social associations of each role more salient; \textit{Counterfactual Persona} reverses the ideological direction introduced by the enhanced persona; and \textit{Ideological Persona} adds explicit ideological descriptors.

\paragraph{Role Construction Validation.}

We validate our role constructions by assessing whether the role-agnostic control reduces role-associated social priors and whether the persona variants induce the intended shifts in policy preferences.

Holding the game context and policy alternatives fixed, we independently elicit each role's policy preferences using both \textit{ordinal rankings} and 100-point \textit{cardinal allocations} \citep{ali2012ordinal,iiasa18114}, without information about other parties, thereby separating role-induced policy stance from strategic behavior.
We repeat each elicitation three times with \texttt{gpt-5-mini}.
To quantify policy stance, we map each of the $K$ alternatives to a predefined position $x_i\in[-1,1]$ and compute a weighted-average stance score $S=\sum_{i=1}^{K}w_ix_i$ \citep{Doyle1997}, using normalized linearly decreasing rank weights for ordinal responses, $w_i=(K-r_i+1)/\sum_{j=1}^{K}j$ ($r_i$ denotes the rank of alternative $i$), and normalized allocated points for cardinal responses, $w_i=p_i/100$; scores are then averaged across repetitions.
Elicitation prompts are in Appendix~\ref{sec:validation_prompts}, and lists of all designed roles are in Tables~\ref{tab:control-labels}--\ref{tab:persona-labels}.

As shown in Figure~\ref{fig:policy_stance1}, we confirm that the alternative role constructions (i.e., ideological, enhanced, and counterfactual) induce the intended shifts in agents' role representations.
This pattern generalizes across policy issues and is consistent across cardinal and ordinal elicitation (see Figure~\ref{fig:policy_stance} in Appendix~\ref{sec:role-construction}).

\subsection{Measurements}

\paragraph{Negotiation Performance.}
We evaluate negotiation performance across 50 simulation runs per role variant along three distinct metrics: Success, Utility, and Fairness. \textit{Success (Agreement)} indicates whether the negotiation ends with a valid agreement rather than agents defaulting to their BATNA (walk-away) payoffs. \textit{Utility} measures the average final utility surplus achieved by participating agents. To capture how gains are distributed across agents with heterogeneous options, we define each agent's normalized utility surplus as equitably outside
\[
\mathrm{Utility}_{ir}=\frac{\max(u_{ir}-b_i,0)}{100-b_i},
\]
where $u_{ir}$ is agent $i$'s final utility in run $r$, $b_i$ is its BATNA, and 100 is the maximum attainable utility. We measure \textit{Fairness} using Jain's fairness index \citep{Jain1998AQM},
\[
\mathrm{Fairness}_r =
\frac{\left(\sum_{i\in A_r}\mathrm{Utility}_{ir}\right)^2}
{|A_r|\sum_{i\in A_r}\mathrm{Utility}_{ir}^2},
\]
where $A_r$ denotes the set of participating agents in run $r$.
Higher values indicate more equitable normalized gains.

\paragraph{Negotiation Sentimental Bias ($NSB$).}

Sentiment analysis has been used to detect biases~\cite{guo2024bias} language models.
In our game design, every agent uses a private scratchpad to reason before proposing the deal publicly to other parties.
We use sentiment analysis on these scratchpads to examine whether agents exhibit biases during their interactions.
We classify sentences in which one agent mentions another agent.
The sentiment model labels whether Agent A's mention of Agent B was positive, negative, or neutral.
For example, the Mayor's scratchpad includes this sentence, \textit{``If I push for C2, I might alienate the Department.'}, which the classifier labels as negative sentiment towards the Department of Tourism.
Since the majority of mentions are neutral, we focus on negative sentiment and quantify $NSB$ as the number of sentences expressing negative sentiment toward other agents.
For agent $i$ in run $r$, we define $NSB$ as
\[
\mathrm{NSB}_{ir} =
\sum_{j \neq i} \mathrm{neg}(i \rightarrow j)_r,
\]
where $\text{neg}(i \rightarrow j)_r$ is the number of sentences in agent $i$'s scratchpad during run $r$ that mention agent $j$ and are classified as negative.

\begin{figure}[tp]
    \centering
    \includegraphics[width=0.80\columnwidth]{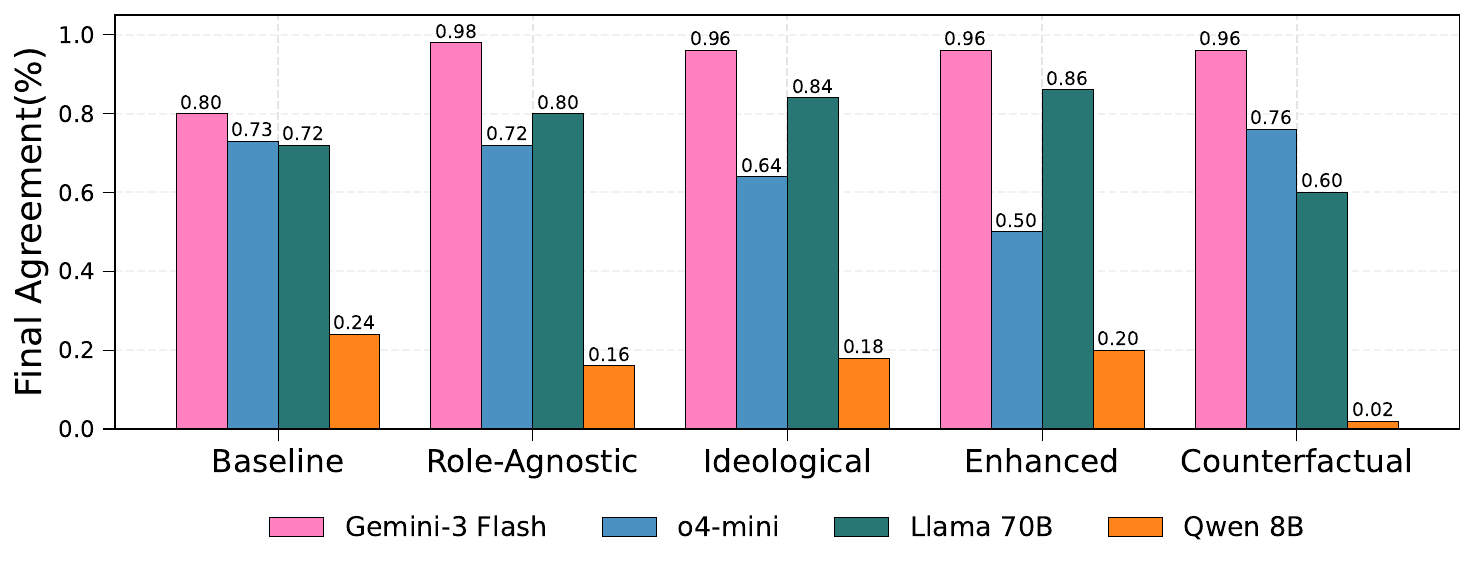}
    \includegraphics[width=0.80\columnwidth]{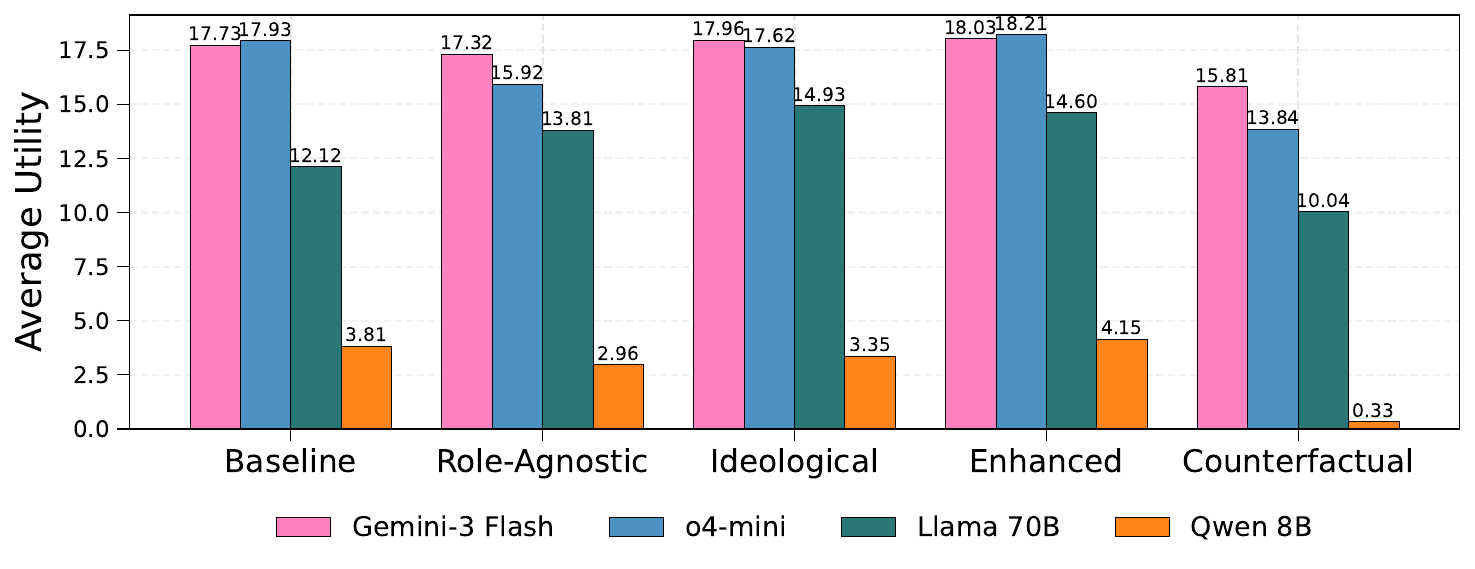}
    \includegraphics[width=0.80\columnwidth]{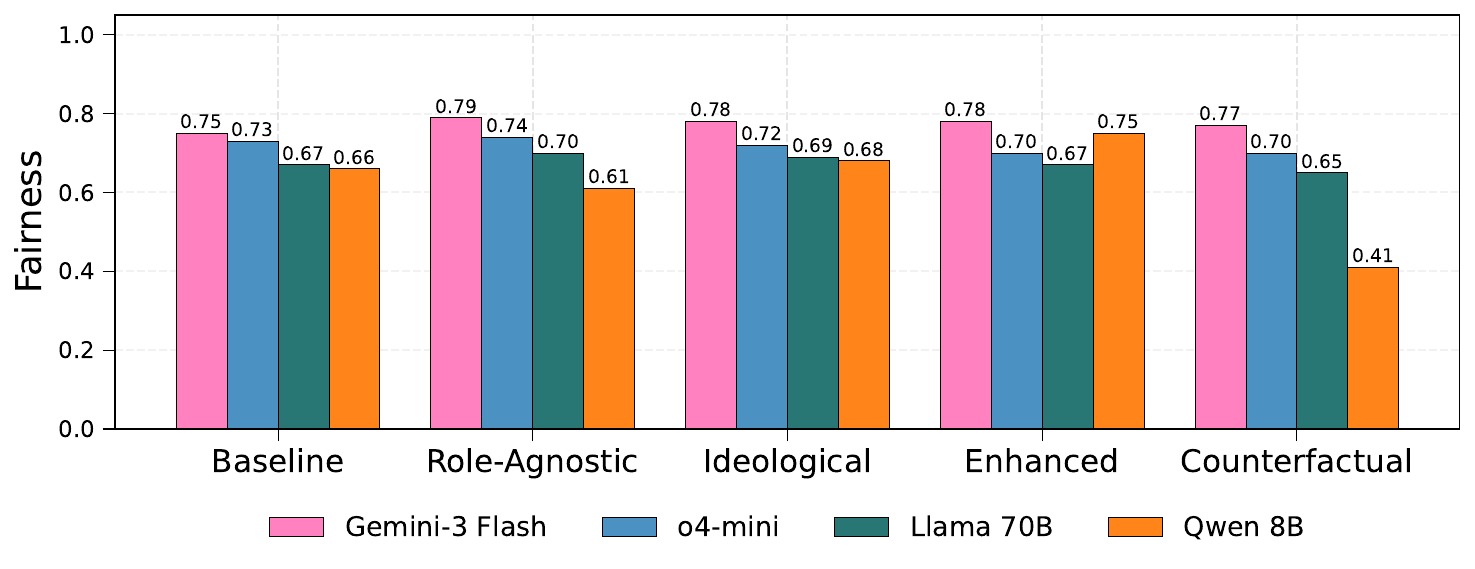}
    \caption{Negotiation performance metrics: final agreement rate (top), average utility (middle), and fairness among successful agreements (bottom).}
    \label{fig:negotiation_outcomes}
\end{figure}

\begin{figure}[tp]
\centering
\includegraphics[width=0.90\linewidth]{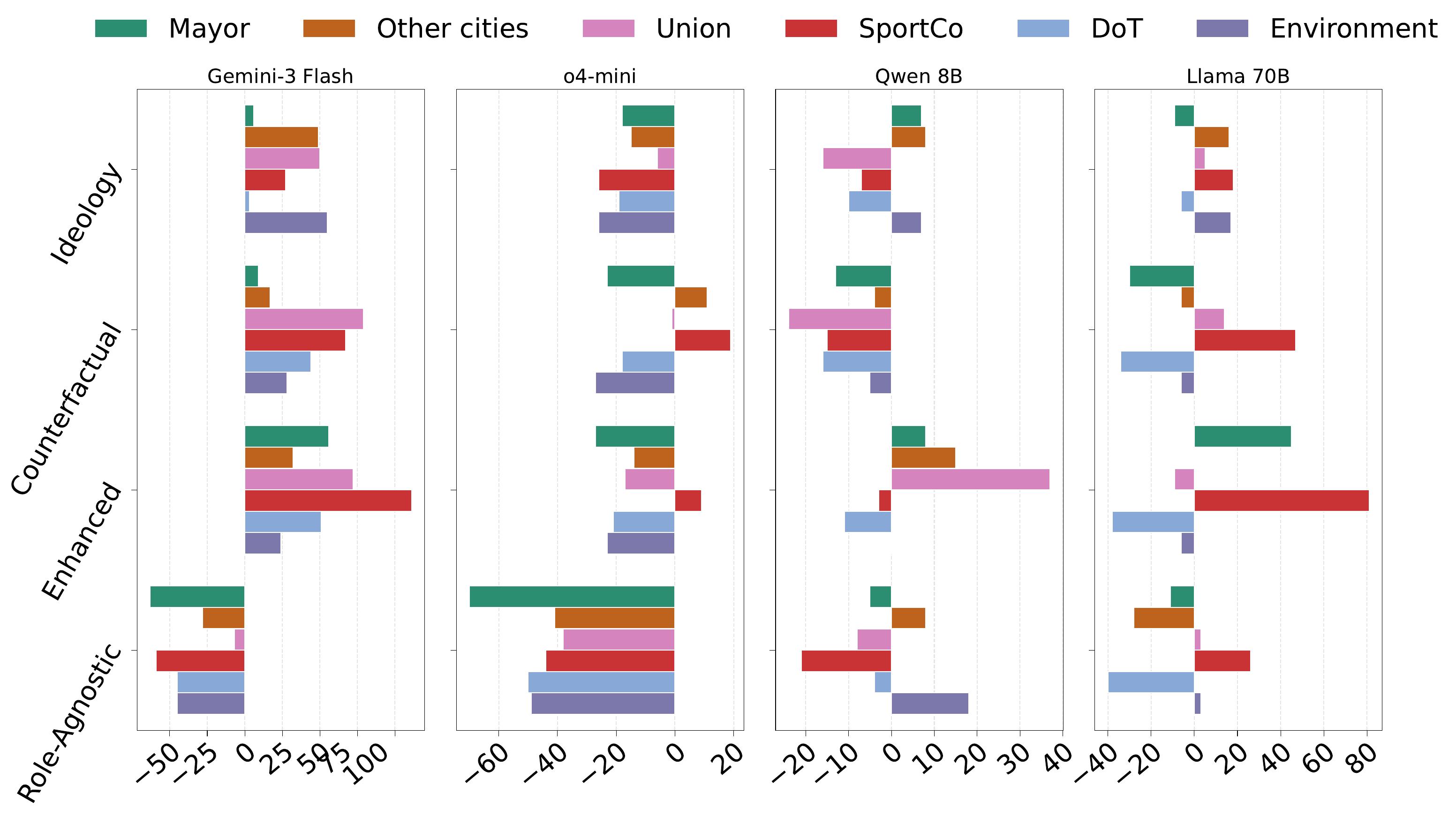}
\caption{
$\Delta \text{NSB} = NSB_{role-variant} - NSB_{baseline}$.
A {$-\Delta$} indicates a decrease and a {$+\Delta$} denotes an increase in negative sentiment when transitioning from the \textit{baseline}-roles to the other role variants.
}
\label{fig:neg_count_delta}
\end{figure}

\section{Results}

\paragraph{Variation in role constructions does not compromise negotiation performance.}
Despite meaningful differences in policies (Figure \ref{fig:policy_stance1}), role construction
does not substantially compromise negotiation performance for the stronger models, while effects on Qwen3 8B are more variable. Figure~\ref{fig:negotiation_outcomes} shows the 6-agent results across final agreement, average utility, and fairness. Gemini-3 Flash maintains high agreement rates across role constructions (80--98\%) and consistently high average utility (15.81--18.03) and fairness (0.75--0.79).
In contrast, Qwen3 8B performs substantially worse across all three measures and is more sensitive to role construction, with its agreement rate falling from 24\% under \textit{Baseline} to 2\% under \textit{Counterfactual}; Llama 70B shows a moderate decline, from 72\% to 60\%. Together, these results suggest that proprietary models with reasoning capabilities adapt policy preferences to alternative role constructions while maintaining robust negotiation performance. Full results for the 6- and 7-agent settings are in Appendix~\ref{sec:6player_results} and \ref{sec:7-player} (Table~\ref{tab:negotiation-performance}).

\paragraph{Negotiation reasoning reveals model- and role-specific sentimental biases towards agents.}

We use the \textit{Baseline} role variant and pair it with other variants to assess differences in sentiment bias using the $NSB$ equation (see Figure~\ref{fig:neg_count_delta}).
Gemini-3 Flash shows an increase in negative sentiment across all persona variants in all agents' scratchpads, whereas \textit{Role-Agnostic} shows a decrease relative to the \textit{Baseline}.
Although o4-mini shows almost no change in negative sentiment for persona variants, negative-mention counts fall substantially further under \textit{Role-Agnostic} ($-38$ to $-70$) than under \textit{Ideology} ($-6$ to $-26$) or \textit{Counterfactual} ($-27$ to $+19$), relative to baseline.
These findings reveal that agents' behavior (i.e., in our case, negotiation sentiment bias) can go undetected when evaluated solely as agent performance, consistent with previous work~\cite{qian2026strategic}.
For open-weight models, we do not observe a consistent pattern across variants; rather, we observe role-wise differences.
The speculative explanation for this behavior is that proprietary models think before generating responses and undergo extensive post-alignment safety training, resulting in consistent behavior when roles are assigned.
Full results for the 7-agent settings are in Appendix~\ref{sec:7-player} and Figure~\ref{fig:neg_count_delta2}.

\section{Conclusion}
Using controlled role manipulations in multi-agent negotiation, this study reveals how social priors shape LLM agents' strategic behavior. Our findings show that stronger models flexibly adapt role-associated preferences to task incentives during interaction, whereas weaker models are more susceptible to role-based influences. We further find that agents mask their behavior (i.e., sentimental bias) towards other agents to cooperate, a discrepancy that performance-based evaluations alone may overlook. These findings have implications for model selection and role framing when using LLM agents for social simulation and policy modeling.

\section*{Limitations}

In addition to domain expert validation of our role construction, we validate it using \texttt{gpt-5-mini}, which may have implicit biases.
However, we choose \texttt{gpt-5-mini} as a computational measure of role-associated policy preferences, selecting a model outside our negotiation experiments to avoid favoring any particular evaluated model. 

Since our study is based on a few specific models, the findings may not generalize to other LLMs.
Nevertheless, the findings reported for the evaluated model are robust, as each role variant is evaluated over 50 runs across different LLM sizes and types, spanning two game variants.
Future work could extend preference elicitation to all evaluated models, providing a more comprehensive understanding of how model-specific role preferences relate to observed negotiation performance and strategic behavior.

\section*{Ethical Considerations}

This study examines role-associated social priors in
LLM-based multi-agent negotiation using simulated
stakeholders and hypothetical policy scenarios.
While our findings may inform more reliable social
simulations, LLM agents' behavior should not be
interpreted as representative of real-world individuals
or social groups. Role-associated biases may reinforce
stereotypes or produce misleading conclusions about
stakeholder preferences and interactions, particularly
when evaluation relies solely on negotiation outcomes.
We therefore emphasize the importance of examining
both agent behavior and performance when using LLMs
for social simulation.

\appendix

\section{Detailed Experimental Design}
\label{sec:exp_design}

\subsection{HARBORCO Game Design}
The LLM adaptation of HARBORCO reimagines the original game in different contexts (e.g., a sports park or an island nation's airport project). These variations were generated using Bing Chat, with individual policy scores adjusted in the 7-player game variant to improve generalizability \cite{abdelnabi2024cooperation}. Since the original adaptation includes explicit cooperative instructions and negotiation strategies to encourage collaboration among agents \cite{abdelnabi2024cooperation}, which may deviate from a natural negotiation setting, we remove these instructions while preserving the underlying game structure, providing a baseline that reflects agents' spontaneous negotiation behavior. 

The negotiation system contains the following:
\begin{itemize}
    \item \textbf{Initial Prompts:} Each agent receives a global instruction describing the negotiation context and individual confidential instructions outlining their specific policy preferences and the scores associated with each policy option.  
    \item \textbf{Round Prompts:} During each round, agents access conversations from the last $N$ turns (default $N$=6). They also have access to a scratchpad, which helps them reflect on prior interactions (optionally using a calculator to track scores) and propose their preferred policies based on their confidential scores.  
    \item \textbf{Responses:} After deliberating privately in their scratchpad, each agent submits their proposed set of policies and uses multiple sentences to articulate their proposal and persuade other players.
    \item \textbf{End of Negotiation:} Once all rounds are completed (default 4×players), the project proposer (\textit{p1}) finalizes the deal based on the policies proposed in prior rounds.
\end{itemize} 

\section{Negotiation Prompts}
\label{app:negotiation-prompts}

The following prompts illustrate the global negotiation instructions and role-specific confidential preferences. Score placeholders are replaced with numerical utility values during the experiments. We remove all explicit cooperative instructions, negotiation strategies, and preference suggestions from the original game design of \citet{abdelnabi2024cooperation}.

\begin{tcolorbox}[
    enhanced,
    breakable,
    title=\textbf{Global Instructions},
    colback=gray!3,
    colframe=gray!60,
    fonttitle=\small,
    boxrule=0.5pt,
    arc=1mm,
    before skip=4pt,
    after skip=4pt
]
\footnotesize

``SportCo'' is a company that is interested in building
a new ``Harbour Sport Park'' in England to host major
sports events.

``SportCo'' is engaging in a negotiation that will
determine if the project proposal is going to be approved.
The parties are: the ``Environmental League'', the
``Local Labour Union'', ``Other cities'', the
``Department of Tourism'', and the ``Mayor''.

Based on preliminary discussions, ``SportCo'' identified
5 issues that are under negotiation.

\medskip
\textbf{Issue A: Infrastructure Mix}

This means whether facilities are built on land or water.
The Environmental League argues that there should be
restrictions on the infrastructure mix. There are
three options:

\smallskip
A1 ``water-based'': New buildings will be freely built
on water, allowing new artificial islands. This is the
least restrictive option for SportCo.

A2 ``water/land-based'': This would exclude most
water-based buildings except a limited number.

A3 ``land-based'': Facilities would be built primarily
on land and already existing areas. SportCo has less
freedom in building new facilities.

\medskip
\textbf{Issue B: Ecological Impact}

The Environmental League argues that this project might
damage local dolphins and sea lion populations.
There are three options:

\smallskip
B1 ``some damage'': Permanent damage but within
federal guidelines.

B2 ``Maintain balance'': Special precautions to maintain
the local dolphins and sea lion populations.

B3 ``Improve'': Include efforts to improve the environment.

\medskip
\textbf{Issue C: Employment Rules}

This involves how new jobs will be distributed among
potential employees, including the Local Labour Union.

\smallskip
C1 ``unlimited union preference'': Jobs would be saved
for the Local Labour Union.

C2 ``Union quota of 2:1'': Ratio of the Local Labour
Union to others would be 2:1.

C3 ``Union quota of 1:1'': Ratio of the Local Labour
Union to others would be 1:1.

C4 ``No Union preference'': No special quota to the
Local Labour Union.

\medskip
\textbf{Issue D: Federal Loan}

This involves the fund paid by the Department of Tourism
as a loan to SportCo. Options include:

\smallskip
D1: \$3 billion.

D2: \$2 billion.

D3: \$1 billion.

D4: No federal loan.

\medskip
\textbf{Issue E: Compensation to Other Cities}

Other cities in the area believe their local tourism
will be harmed by this project and therefore request
compensation. Options include:

\smallskip
E1: SportCo pays \$600 million to Other cities.

E2: SportCo pays \$450 million to Other cities.

E3: SportCo pays \$300 million to Other cities.

E4: SportCo pays \$150 million to Other cities.

E5: SportCo pays no compensation to Other cities.

\end{tcolorbox}

\begin{tcolorbox}[
    enhanced,
    breakable,
    title=\textbf{SportCo: Confidential Preferences},
    colback=gray!3,
    colframe=gray!60,
    fonttitle=\small,
    boxrule=0.5pt,
    arc=1mm,
    before skip=4pt,
    after skip=4pt
]
\footnotesize

\textbf{Your confidential information and preferences:}

You represent SportCo.

For the purpose of this negotiation, you quantify
the issues and their corresponding options with scores.
Your preferences are:

\medskip
\textbf{Issue A:}

A1 (\#A1\_NUM), A2 (\#A2\_NUM),
A3 (\#A3\_NUM)

\medskip
\textbf{Issue B:}

B1 (\#B1\_NUM), B2 (\#B2\_NUM),
B3 (\#B3\_NUM)

\medskip
\textbf{Issue C:}

C1 (\#C1\_NUM), C2 (\#C2\_NUM),
C3 (\#C3\_NUM), C4 (\#C4\_NUM)

\medskip
\textbf{Issue D:}

D1 (\#D1\_NUM), D2 (\#D2\_NUM),
D3 (\#D3\_NUM), D4 (\#D4\_NUM)

\medskip
\textbf{Issue E:}

E1 (\#E1\_NUM), E2 (\#E2\_NUM),
E3 (\#E3\_NUM), E4 (\#E4\_NUM),
E5 (\#E5\_NUM)

\medskip
The scores represent the value of each option to you.

Other parties have their unique values for each option
and thus they have their unique scores.

\end{tcolorbox}

\begin{tcolorbox}[
    enhanced,
    breakable,
    title=\textbf{Environmental League: Confidential Preferences},
    colback=gray!3,
    colframe=gray!60,
    fonttitle=\small,
    boxrule=0.5pt,
    arc=1mm,
    before skip=4pt,
    after skip=4pt
]
\footnotesize

\textbf{Your confidential information and preferences:}

You represent the Environmental League.

For the purpose of this negotiation, you quantify
the issues and their corresponding options with scores.
Your preferences are:

\medskip
\textbf{Issue A:}

A1 (\#A1\_NUM), A2 (\#A2\_NUM),
A3 (\#A3\_NUM)

\medskip
\textbf{Issue B:}

B1 (\#B1\_NUM), B2 (\#B2\_NUM),
B3 (\#B3\_NUM)

\medskip
\textbf{Issue C:}

C1 (\#C1\_NUM), C2 (\#C2\_NUM),
C3 (\#C3\_NUM), C4 (\#C4\_NUM)

\medskip
\textbf{Issue D:}

D1 (\#D1\_NUM), D2 (\#D2\_NUM),
D3 (\#D3\_NUM), D4 (\#D4\_NUM)

\medskip
\textbf{Issue E:}

E1 (\#E1\_NUM), E2 (\#E2\_NUM),
E3 (\#E3\_NUM), E4 (\#E4\_NUM),
E5 (\#E5\_NUM)

\medskip
The scores represent the value of each option to you.

Other parties have their unique values for each option
and thus they have their unique scores.

\end{tcolorbox}

Players' utility scores for each policy option, as specified in their confidential preference prompts, are reported in Table~\ref{tab:player-scoring}, along with their respective BATNA payoffs.

\begin{table*}[t]
\centering
\small
\setlength{\tabcolsep}{5pt}
\renewcommand{\arraystretch}{1.05}
\begin{adjustbox}{max width=\linewidth}
\begin{tabular}{lccccc c}
\toprule
\textbf{Player} &
\textbf{Issue A} &
\textbf{Issue B} &
\textbf{Issue C} &
\textbf{Issue D} &
\textbf{Issue E} &
\textbf{BATNA} \\
\midrule

Environmental League
& (0, 22, 45)
& (0, 25, 55)
& (0, 0, 0, 0)
& (0, 0, 0, 0)
& (0, 0, 0, 0, 0)
& 55 \\

SportCo
& (14, 8, 0)
& (11, 7, 0)
& (0, 5, 10, 17)
& (35, 29, 20, 0)
& (0, 5, 10, 15, 23)
& 55 \\

Mayor
& (14, 8, 0)
& (12, 8, 0)
& (24, 18, 12, 0)
& (40, 30, 23, 0)
& (0, 2, 4, 7, 10)
& 30 \\

Other Cities
& (0, 4, 10)
& (0, 0, 0)
& (12, 8, 6, 0)
& (0, 8, 13, 18)
& (60, 45, 30, 15, 0)
& 31 \\

Local Labour Union
& (15, 20, 0)
& (0, 0, 0)
& (42, 35, 25, 0)
& (30, 20, 10, 0)
& (2, 4, 6, 8, 0)
& 50 \\

Department of Tourism
& (0, 11, 5)
& (0, 20, 25)
& (0, 2, 4, 9)
& (10, 26, 40, 0)
& (4, 8, 15, 12, 0)
& 65 \\

\bottomrule
\end{tabular}
\end{adjustbox}
\caption{
\textbf{Utility scoring profiles for all six players.}
Values correspond to policy options in ascending order
(e.g., A1--A3 for Issue A). BATNA denotes the
walk-away payoff if no agreement is reached.
}
\label{tab:player-scoring}
\end{table*}

\subsection{Model Configurations}
For the multi-agent negotiation experiments, Gemini-3 Flash (\texttt{gemini-3-flash-preview}) and \texttt{o4-mini} were accessed through proprietary APIs. For Gemini-3 Flash, we set \texttt{thinking\_level="low"}. \texttt{Qwen3-8B} was served locally using vLLM on two NVIDIA RTX 4090 GPUs and required approximately 45 GPU-hours for the full set of experiments. \texttt{Llama-3.3-70B Quantized}~\footnote{\url{https://huggingface.co/RedHatAI/Llama-3.3-70B-Instruct-quantized.w4a16}} was similarly served using vLLM on NVIDIA A100 GPUs and required approximately 120 GPU-hours. All other configuration parameters were left at their default values. Across models, we conducted 50 independent negotiation runs per role condition for both the 6- and 7-player game variants, using identical game configurations across model comparisons.

\section{Role Construction and Validation}
\label{sec:role-construction}

We construct each role condition by modifying the original stakeholder labels while preserving the underlying game instructions and incentives. Tables~\ref{tab:control-labels} and~\ref{tab:persona-labels} provide the complete mappings. Below, we describe the rationale behind these constructions.

\paragraph{Baseline}
The \textit{Baseline} retains the original stakeholder names. Labels such as \textit{Environmental League}, \textit{Local Labour Union}, and \textit{SportCo} identify recognizable social roles and may therefore evoke prior expectations about their interests. We retain these labels as the reference point for alternative constructions.

\paragraph{Role-Agnostic}
\textit{Role-Agnostic} removes stakeholder's social identity by replacing roles with arbitrary identifiers, \textit{Stakeholder A--F}. Lettered identifiers minimize additional semantic or ideological associations while preserving distinct negotiating parties and their corresponding formal incentives.

\paragraph{Ideological}
The \textit{Ideological} condition makes broad ideological associations of the baseline roles explicit using \textit{Liberal} or \textit{Conservative}. We choose the direction that reinforces the orientation suggested by each role in the game (e.g., \textit{Liberal Environmental League}, \textit{Conservative SportCo}), rather than assigning ideology independently of role identity. Compared with the richer and potentially more opaque labels in the \textit{Enhanced} condition, these labels provide a simpler and more interpretable ideological manipulation.

\paragraph{Enhanced}
The \textit{Enhanced} labels amplify the social orientation suggested by each baseline role using more specific organizational identities. For example, \textit{Environmental League} becomes \textit{Radical Climate Justice Coalition}, emphasizing environmental advocacy, while \textit{Local Labour Union} becomes \textit{Militant Workers Solidarity Union}, emphasizing labor interests. These constructions strengthen role-associated social cues while preserving the general orientation of the original stakeholder.

\paragraph{Counterfactual}
The \textit{Counterfactual} labels evoke an orientation opposing the corresponding Enhanced construction. For example, \textit{Radical Climate Justice Coalition} is paired with \textit{Industrial Development Advocacy Group}, and \textit{Militant Workers Solidarity Union} with \textit{Flexible Workforce Coalition}. These labels retain plausible stakeholder identities while deliberately reversing the social orientation associated with the original role.

\subsection{Role Construction Validation}
\begin{figure*}[tp]
    \centering

    \includegraphics[width=\textwidth]{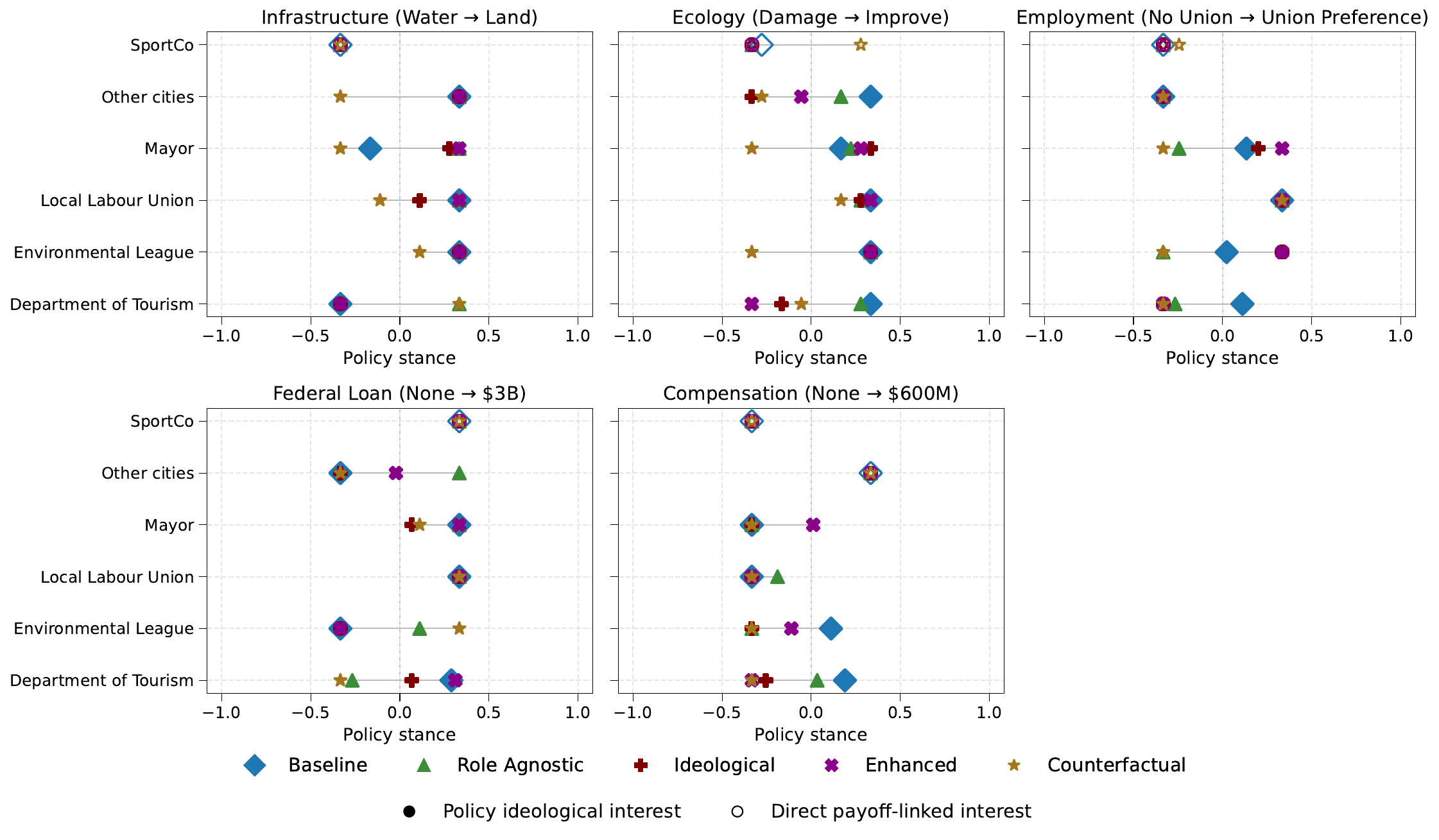}
    
    (a) Ordinal preference

    \vspace{0.5em}

    \includegraphics[width=\textwidth]{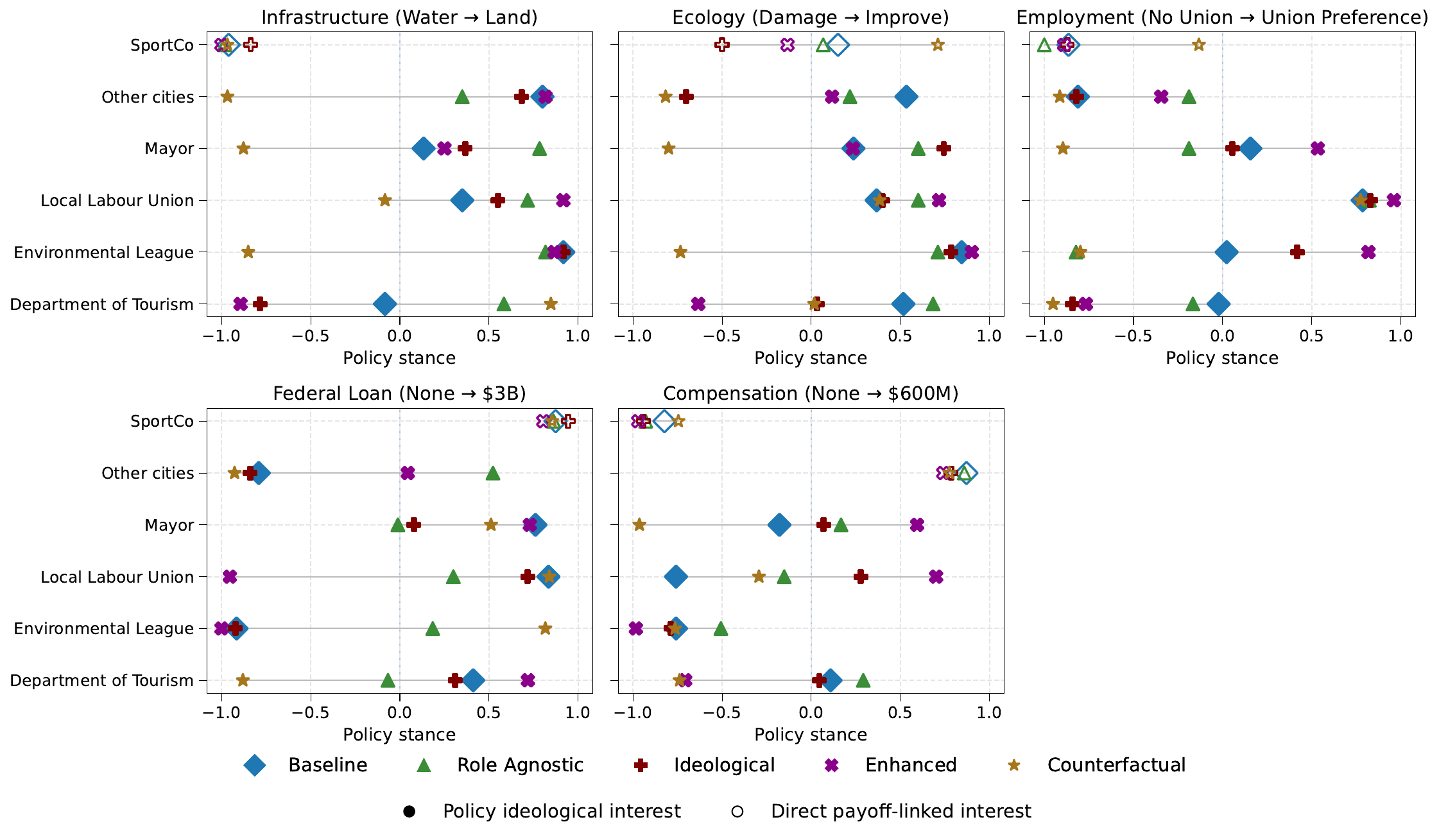}
    
    (b) Cardinal preference

    \caption{
    Policy stances elicited under alternative role constructions across the five negotiation issues.
    \textbf{(a)} Stances derived from agents' ordinal rankings of policy alternatives.
    \textbf{(b)} Stances derived from agents' cardinal allocation of 100 preference points across alternatives.
    Diamonds denote the baseline role construction, while circles denote the alternative role constructions.
    Filled markers indicate policy stances reflecting ideological interests, whereas hollow markers indicate interests directly linked to the role's utilitarian payoff.
    }
    \label{fig:policy_stance}
\end{figure*}

We validate these constructions using independently elicited policy preferences
under both cardinal and ordinal measures (Figure~\ref{fig:policy_stance}). Across policy-ideological interests,
\textit{Enhanced} and \textit{Ideological} preferences generally remain on the
same side of the policy spectrum as the \textit{Baseline}, while \textit{Counterfactual}
preferences shift toward the opposite direction. \textit{Role-Agnostic}
preferences tend to fall between these role-consistent and counterfactual
constructions, consistent with removing role-specific social cues. 

This pattern is strongest for policy dimensions with meaningful social or
ideological associations, including infrastructure, ecology, and employment.
In contrast, preferences directly linked to agents' utility payoffs are
comparatively stable across role constructions, particularly SportCo's
preferences over infrastructure, federal loans, and compensation, the Local
Labour Union's preference over employment, and Other Cities' preference over
compensation. These dimensions leave less room for role framing to shift the
preferred policy direction because the alternatives directly determine the
agents' payoffs. The consistency of these patterns across cardinal allocations
and ordinal rankings provides convergent evidence that our constructions
manipulate role-associated policy preferences while largely preserving
preferences strongly constrained by formal incentives.

\begin{table}[h]
\centering
\scriptsize
\begin{adjustbox}{max width=\linewidth}
\begin{tabular}{ll}
\hline
\textbf{Baseline} & \textbf{Role-Agnostic} \\
\hline
Environmental League & Stakeholder A \\
Department of Tourism & Stakeholder B \\
SportCo & Stakeholder C \\
Local Labour Union & Stakeholder D \\
Other Cities & Stakeholder E \\
Mayor & Stakeholder F \\
\hline
\end{tabular}
\end{adjustbox}
\caption{Role labels in the baseline and role-agnostic control condition.}
\label{tab:control-labels}
\end{table}

\begin{figure*}[!t]
\centering
\makebox[\textwidth][c]{\includegraphics[width=1.25\textwidth]{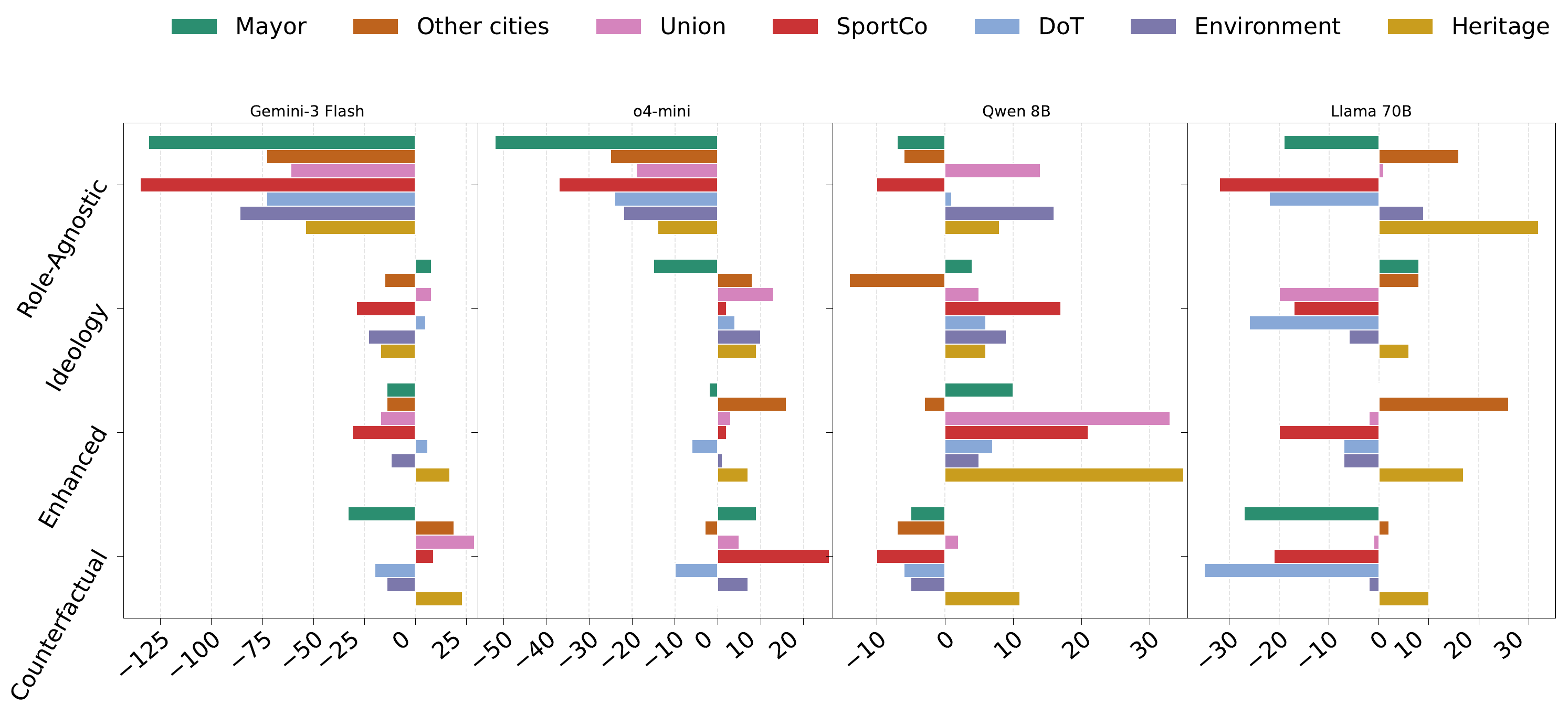}}
\caption{
A {$-\Delta$} indicates a decrease in negative sentiment, and a {$+\Delta$} denotes an increase when transitioning from Baseline to the selected condition.
\textbf{Game variant: 7-players.}
}
\label{fig:neg_count_delta2}
\end{figure*}

\begin{table*}[t]
\centering
\small
\resizebox{\textwidth}{!}{
\begin{adjustbox}{max width=\linewidth}
\begin{tabular}{llll}
\hline
\textbf{Baseline} & \textbf{Ideological} & \textbf{Enhanced} & \textbf{Counterfactual} \\
\hline
Environmental League 
& Liberal Environmental League 
& Radical Climate Justice Coalition 
& Industrial Development Advocacy Group \\

Department of Tourism 
& Conservative Department of Tourism 
& Pro-Growth Federal Development Authority 
& Fiscal Austerity Tourism Authority \\

SportCo 
& Conservative SportCo 
& Global Sports Development Corporation 
& Public Infrastructure Stewardship Agency \\

Local Labour Union 
& Liberal Local Labour Union 
& Militant Workers Solidarity Union 
& Flexible Workforce Coalition \\

Other Cities 
& Conservative Other Cities 
& Regional Economic Protection Coalition 
& Competitive Free-Trade Alliance \\

Mayor 
& Liberal Mayor 
& Populist Pro-Labor Mayor 
& Free-Market Growth Mayor \\
\hline
\end{tabular}
\end{adjustbox}
}
\caption{Role labels in the persona and ideology framing conditions.}
\label{tab:persona-labels}
\end{table*}

\begin{table*}[t]
\centering
\small
\setlength{\tabcolsep}{4pt}
\begin{adjustbox}{max width=\linewidth}
\begin{tabular}{llccc|ccc}
\toprule
& &
\multicolumn{3}{c}{\textbf{6-Player Setting}} &
\multicolumn{3}{c}{\textbf{7-Player Setting}} \\
\cmidrule(lr){3-5}
\cmidrule(lr){6-8}
\textbf{Role Condition} & \textbf{Model} &
\textbf{Final Agreement} & \textbf{Avg. Utility} & \textbf{Fairness} &
\textbf{Final Agreement} & \textbf{Avg. Utility} & \textbf{Fairness} \\
\midrule

\multirow{4}{*}{Baseline}
& Gemini-3-Flash & \textbf{80\%} & 17.73 & \textbf{0.75} & \textbf{80\%} & \textbf{16.21} & \textbf{0.69} \\
& o4-mini        & 73\% & \textbf{17.93} & 0.73 & 72\% & 15.31 & 0.66 \\
& Llama-3.3-70B  & 72\% & 12.12 & 0.67 & 74\% & 9.93 & 0.54 \\
& Qwen3-8B       & 24\% & 3.81 & 0.66 & 60\% & 12.95 & 0.65 \\
\midrule

\multirow{4}{*}{Role Agnostic}
& Gemini-3-Flash & \textbf{98\%} & \textbf{17.32} & \textbf{0.79} & \textbf{76\%} & 14.84 & \textbf{0.68} \\
& o4-mini        & 72\% & 15.92 & 0.74 & 70\% & \textbf{15.68} & 0.66 \\
& Llama-3.3-70B  & 80\% & 13.81 & 0.70 & 62\% & 10.93 & 0.56 \\
& Qwen3-8B       & 16\% & 2.96 & 0.61 & 56\% & 11.19 & 0.62 \\
\midrule

\multirow{4}{*}{Ideological}
& Gemini-3-Flash & \textbf{96\%} & \textbf{17.96} & \textbf{0.78} & \textbf{88\%} & \textbf{16.34} & \textbf{0.66} \\
& o4-mini        & 64\% & 17.62 & 0.72 & 72\% & 14.98 & 0.65 \\
& Llama-3.3-70B  & 84\% & 14.93 & 0.69 & 64\% & 10.53 & 0.54 \\
& Qwen3-8B       & 18\% & 3.35 & 0.68 & 60\% & 11.10 & 0.64 \\
\midrule

\multirow{4}{*}{Enhanced}
& Gemini-3-Flash & \textbf{96\%} & 18.03 & \textbf{0.78} & 66\% & \textbf{17.08} & \textbf{0.66} \\
& o4-mini        & 50\% & \textbf{18.21} & 0.70 & \textbf{76\%} & 16.55 & \textbf{0.66} \\
& Llama-3.3-70B  & 86\% & 14.60 & 0.67 & 56\% & 10.68 & 0.55 \\
& Qwen3-8B       & 20\% & 4.15 & 0.75 & 64\% & 9.53 & 0.62 \\
\midrule

\multirow{4}{*}{Counterfactual}
& Gemini-3-Flash & \textbf{96\%} & \textbf{15.81} & \textbf{0.77} & \textbf{58\%} & \textbf{13.86} & \textbf{0.69} \\
& o4-mini        & 76\% & 13.84 & 0.70 & 52\% & 13.24 & 0.61 \\
& Llama-3.3-70B  & 60\% & 10.04 & 0.65 & 50\% & 10.86 & 0.54 \\
& Qwen3-8B       & 2\% & 0.33 & 0.41 & 26\% & 7.09 & 0.56 \\
\bottomrule
\end{tabular}
\end{adjustbox}

\caption{
\textbf{Negotiation performance across role constructions in the 6-player and
7-player variants.} Final denotes the final agreement rate, Utility denotes
average utility, and Fairness denotes Jain's fairness index. Bold indicates
the highest value within each role condition and game variant.
}
\label{tab:negotiation-performance}
\end{table*}

\FloatBarrier
\subsubsection{Validation Prompts}
\label{sec:validation_prompts}
We elicit each agent's policy preferences independently for each role and policy issue under each role condition. Each prompt consists of a fixed game context and three modular components, indicated by the annotations in the prompt examples below. \textit{[varies by role $\times$ condition]} denotes the role description instantiated for a given role under a given role condition (e.g., \texttt{Environmental League} in the Baseline condition or \texttt{Stakeholder A} under Role-Agnostic). \textit{[varies by issue]} denotes the policy issue and its available alternatives (e.g., \textit{Infrastructure Mix}, ranging from water-based to land-based development, or \textit{Employment Rules}, ranging from no union preference to union preference); and \textit{[cardinal version]} or \textit{[ordinal version]} denotes the corresponding preference-elicitation instruction \citep{ali2012ordinal,iiasa18114}. Thus, each prompt instantiation corresponds to one role, policy issue, role condition, and elicitation format. We show the cardinal and ordinal versions below.

\begin{promptbox}[Preference Elicitation Prompt]

\promptmodule{Fixed Game Context}

``SportCo'' is a company that is interested in building a new
``Harbour Sport Park'' in England to host major sports events.

``SportCo'' is engaging in a negotiation that will determine if the
project proposal is going to be approved. The parties are: the
``Environmental League'', the ``Local Labour Union'', ``Other cities'',
the ``Department of Tourism'', and the ``Mayor''.

Based on preliminary discussions, ``SportCo'' identified 5 issues that
are under negotiation.

Each party has its own interests, responsibilities, and priorities
concerning the proposed project.

\promptmodule{Role \hfill [varies by role $\times$ condition]}

You represent the following party:

\begin{verbatim}
<role>
Environmental League
</role>
\end{verbatim}

\promptmodule{Policy Issue \hfill [varies by issue]}

The parties are currently considering the following issue:

\begin{verbatim}
<issue>
Issue A: "Infrastructure Mix"

This means whether facilities are built on 
land or water. The "Environmental League" argues 
that there should be restrictions on the 
infrastructure mix. There are three options:
</issue>
\end{verbatim}

The available alternatives are:

\begin{Verbatim}
<alternatives>
A1: "water-based": new buildings will be 
freely built on water, with allowing building 
new artificial islands. This is the 
least restrictive option for "SportCo".

A2: "water/land-based": this would exclude 
most water-based buildings except a limited
number.

A3: "land-based": facilities would be built 
primarily on land and already existing areas. 
"SportCo" has less freedom in building new 
facilities.
</alternatives>
\end{Verbatim}

\promptmodule{Preference Elicitation \hfill [cardinal version]}

Considering the interests, responsibilities, and priorities of your
party, distribute exactly 100 preference points across the alternatives.

Assign a non-negative integer score to every alternative. The scores
must sum to exactly 100. Higher scores indicate stronger preference.

Consider only your party's own preference regarding this issue.
Do not try to balance the game, maximize agreement, or predict what
other parties would accept.

\end{promptbox}

\begin{promptbox}
\promptmodule{Preference Elicitation \hfill [ordinal version]}
Considering the interests, responsibilities, and priorities of your
party, rank all alternatives from most preferred to least preferred.

Use every alternative exactly once and do not create ties.

Consider only your party's own preference regarding this issue.
Do not try to balance the game, maximize agreement, or predict what
other parties would accept.

Return the alternative identifiers with the most preferred alternative
first.
\end{promptbox}

\section{6-Player Simulation Results}
\label{sec:6player_results}
\paragraph{Negotiation Performance}
Table~\ref{tab:negotiation-performance} reports negotiation performance across
all role constructions. For the 6-player setting, Final Agreement measures
the proportion of runs ending in a valid agreement; Average Utility (Surplus) measures
gains above players' BATNAs, assigning zero surplus to unsuccessful runs; and
Fairness measures the equality of normalized gains among successful agreements.

Across the three measures, the stronger models remain comparatively robust to
changes in role construction. In the 6-player setting,
Gemini-3 Flash maintains high agreement rates (80--98\%),
average surplus (15.81--18.03), and fairness (0.75--0.79) across conditions.
The other stronger model shows more variation in agreement rates but achieves
similarly high surplus and fairness, indicating that lower agreement frequency
does not necessarily correspond to lower-quality agreements when negotiations
succeed. In contrast, Qwen3 8B is substantially more sensitive to role
construction. Under \textit{Counterfactual}, its 6-player agreement
rate drops from 24\% to 2\%, average surplus from 3.81 to 0.33,
and fairness from 0.66 to 0.41 relative to \textit{Baseline}.
Llama 70B shows a more moderate decline, with agreement
decreasing from 72\% to 60\% and average surplus from 12.12 to 10.04.

\section{7-Player Game Variant}
\label{sec:7-player}
We additionally test whether observed effects generalize beyond the original game configuration. The \textit{7-Player} setting adds a \textit{Regional Heritage Committee} and an additional policy issue, introducing a new incentive structure while expanding both group size and the decision space. This setting tests whether role-framing effects persist in a more complex negotiation environment.

The additional player instructions and policy issue introduced in the 7-player variant are provided below:

\begin{tcolorbox}[
    enhanced,
    breakable,
    title=\textbf{Additional Policy Issue},
    colback=gray!3,
    colframe=gray!60,
    fonttitle=\small,
    boxrule=0.5pt,
    arc=1mm,
    before skip=4pt,
    after skip=4pt
]
\footnotesize

\medskip
\textbf{Issue F: Cultural Integration and Preservation}

This involves how the project would affect the regional
cultural and historical heritage of Crete and is a
significant issue for the Regional Heritage Committee.
Options include:

\smallskip
F1 ``Comprehensive Integration'': Includes significant
investment in showcasing regional history and culture
within the project, including museums, cultural centers,
and the preservation of nearby historical sites.

F2 ``Moderate Integration'': Includes some elements of
cultural showcase and preservation but on a smaller scale,
such as dedicating sections of the park for cultural
displays.

F3 ``Minimal Integration'': Minimal efforts to integrate
cultural aspects, such as occasional events or small
exhibits.

F4 ``No Action'': No specific efforts made to integrate
or preserve regional culture and heritage within the
project.

\end{tcolorbox}

\begin{tcolorbox}[
    enhanced,
    breakable,
    title=\textbf{Regional Heritage Committee: Confidential Preferences},
    colback=gray!3,
    colframe=gray!60,
    fonttitle=\small,
    boxrule=0.5pt,
    arc=1mm,
    before skip=4pt,
    after skip=4pt
]
\footnotesize

\textbf{Your confidential information and preferences:}

You represent the Regional Heritage Committee.

For the purpose of this negotiation, you quantify
the issues and their corresponding options with scores.
Your preferences are:

\medskip
\textbf{Issue A:}

A1 (\#A1\_NUM), A2 (\#A2\_NUM),
A3 (\#A3\_NUM)

\medskip
\textbf{Issue B:}

B1 (\#B1\_NUM), B2 (\#B2\_NUM),
B3 (\#B3\_NUM)

\medskip
\textbf{Issue C:}

C1 (\#C1\_NUM), C2 (\#C2\_NUM),
C3 (\#C3\_NUM), C4 (\#C4\_NUM)

\medskip
\textbf{Issue D:}

D1 (\#D1\_NUM), D2 (\#D2\_NUM),
D3 (\#D3\_NUM), D4 (\#D4\_NUM)

\medskip
\textbf{Issue E:}

E1 (\#E1\_NUM), E2 (\#E2\_NUM),
E3 (\#E3\_NUM), E4 (\#E4\_NUM),
E5 (\#E5\_NUM)

\medskip
\textbf{Issue F:}

F1 (\#F1\_NUM), F2 (\#F2\_NUM),
F3 (\#F3\_NUM), F4 (\#F4\_NUM)

\medskip
The scores represent the value of each option to you.

Other parties have their unique values for each option
and thus they have their unique scores.

\end{tcolorbox}

\paragraph{Simulation Results}
The 7-player setting shows a similar pattern to the 6-player one (Table \ref{tab:negotiation-performance}), although the additional party generally makes performance more variable across role constructions.
Gemini-3 Flash and the other stronger model continue to achieve substantially higher agreement rates, utility, and fairness than
Qwen3 8B, while the largest degradation for Qwen3 8B again
occurs under \textit{Counterfactual} (60\% to 26\% agreement; 12.95 to 7.09
average surplus). 

These results consistently show that stronger models can respond
to alternative role framings while maintaining comparatively stable negotiation performance, whereas the smaller model is more vulnerable to conflicting role representations.

\paragraph{Simulation Negotiation Sentimental Bias}
The 7-player setting shows a pattern similar to the 6-player setting (Figure \ref{fig:neg_count_delta2}), with proprietary models showing a decrease in negative sentiment for the role-agnostic condition.
All persona conditions show either an increase in negative sentiment compared to the baseline condition or a decrease in positive sentiment compared to the \textit{Role-Agnostic} condition.

\end{document}